\documentclass{rmf-d}
\usepackage{nopageno,rmfbib,multicol,times,epsf,amsmath,amssymb,cite}
\usepackage[T1]{fontenc} %Especial para español (for spanish)
\usepackage[]{caption2}
\usepackage{graphicx}
\usepackage{color}
\usepackage{hyperref}
\def\rmfcornisa{}

\def\rmfcintilla{}
\clearpage \rmfcaptionstyle 
\usepackage{bm}

\newcommand{\pd}[2]{\frac{\partial #1}{\partial #2}}
\newcommand{\dd}[2]{\frac{\mathrm{d} #1}{\mathrm{d} #2}}
\allowdisplaybreaks[1]
\makeatletter
\newenvironment{walign}
{\par\noindent\rule{\dimexpr(0.5\textwidth-0.5\columnsep-0.4pt)}{0.4pt}%
\rule{0.4pt}{6pt}%
\interdisplaylinepenalty=10000 \setlength{\jot}{4pt}%
\align}
{\endalign
\vspace{\belowdisplayskip}\hfill\rule[-6pt]{0.4pt}{6.4pt}%
\rule{\dimexpr(0.5\textwidth-0.5\columnsep-1pt)}{0.4pt}%
\par}
\newenvironment{walignat}[1]
{\par\noindent\rule{\dimexpr(0.5\textwidth-0.5\columnsep-0.4pt)}{0.4pt}%
\rule{0.4pt}{6pt}%
\interdisplaylinepenalty=10000 \setlength{\jot}{4pt}%
\alignat{#1}}
{\endalignat
\vspace{\belowdisplayskip}\hfill\rule[-6pt]{0.4pt}{6.4pt}%
\rule{\dimexpr(0.5\textwidth-0.5\columnsep-1pt)}{0.4pt}%
\par}
\makeatother

\begin{document}
\markboth{I. \"Ozg\"u\c{c}}{Variational symmetries in higher-order theories}

\title{Variational symmetries in higher-order theories}

\author{Irmak \"Ozg\"u\c{c}}
\address{Department of Physics, and Department of Molecular Biology and Genetics,\\
Bo\u{g}azi\c{c}i University, 34342 Bebek, \.{I}stanbul, Turkey.\\
e-mail: irmak.ozguc@std.bogazici.edutr \quad ORCID: 0009-0006-5575-168X}
\maketitle

\begin{abstract}

We study variational symmetries of mechanical systems described by higher-derivative Lagrangians in the Ostrogradsky Hamiltonian formalism. Point transformations induce transformations of the momenta and of the Hamiltonian that preserve the form of the Hamilton equations but are, in general, not canonical. Requiring the Hamiltonian to be invariant yields determining equation for the infinitesimal generators and an explicit constant of motion for each solution. 
Finally, we derive invariants for previously described systems with higher-derivative Lagrangians.
\vspace{1em}
\end{abstract}

\keys{ \bf{\textit{Higher-derivative Lagrangians; Ostrogradsky formalism; variational symmetries; constants of motion; Noether theorem
}} \vspace{4pt}}

\begin{multicols}{2}

\section{Introduction}
\label{sec:intro}

Lagrangians depending on higher order derivatives appear in many areas of physics such as effective field theories and higher-derivative gravity to models. Their canonical description goes back to Ostrogradsky \cite{Ostrogradsky:1850}, who showed how to construct a Hamiltonian with a non-degenerate Lagrangian of arbitrary order by treating the successive time derivatives of the coordinates as independent canonical variables. Higher-order Lagrangians and their symmetries have since been studied from many points of view; see, for example, Refs. ~\cite{deLeon:1995,Ucgun:2018,Cruz:2016,Smilga:2005gb,Boulanger:2018tvl}.

Constants of motion for a Lagrangian can be obtained through their \emph{variational symmetries}, i. e.\ transformations of the extended coordinate space that leave the Lagrangian invariant up to a total time derivative \cite{Olver:2000}.  In Refs.~\cite{TorresdelCastillo:2013,TorresdelCastillo:2017} an elementary procedure for finding infinitesimal generators of such transformations was introduced. This method was extended to Lagrangians with higher-order derivatives in Ref.~\cite{Coban:2021}. More recently, it was shown in Ref \cite{TorresdelCastillo:2025} that the same notion can be formulated directly in the Hamiltonian formalism. When the Hamiltonian is form-invariant under a one-parameter family of such transformations there is an associated constant of motion, and the infinitesimal generators are determined by a single linear equation.

The purpose of the present paper is to combine these two lines of work: we formulate variational symmetries of higher-order Lagrangian systems within the Ostrogradsky Hamiltonian formalism. In Sec.~\ref{sec:transfo2nd} we review the Ostrogradsky formalism for second-order Lagrangians and derive the transformation of the Ostrogradsky momenta and Hamiltonian under a point transformation of the extended configuration space. In Sec.~\ref{sec:symm} we define variational symmetries of the Ostrogradsky Hamiltonian, derive the determining equation for their generators and the associated constants of motion, and compare the result with the Lagrangian approach of Ref.~\cite{Coban:2021}. Section~\ref{sec:examples} contains four examples: the spinning particle, the higher-derivative harmonic oscillator, a non-linear Lagrangian with conformal symmetry, and a degenerate model with a Chern-Simons-like term. In Secs.~\ref{sec:transfonth} and~\ref{hamilnth} we generalise the construction to Lagrangians of arbitrary order $N$ and work out a third-order example. Section~\ref{sec:concl} contains our conclusions.

Throughout the paper, summation over repeated indices is understood unless stated otherwise.

\section{Transformation of Ostrogradsky variables for a second-order Lagrangian}\label{sec:transfo2nd}

\subsection{Ostrogradsky formalism}

Consider a system with $n$ degrees of freedom described by a Lagrangian $L(x_i,\dot{x}_i,\ddot{x}_i,t)$, $i=1,\dots,n$, depending on the generalised accelerations. The corresponding Euler-Lagrange equations,
\begin{equation}
\pd{L}{x_i}-\dd{}{t}\pd{L}{\dot{x}_i}+\frac{\mathrm{d}^2}{\mathrm{d}t^2}\pd{L}{\ddot{x}_i}=0\,,
\label{eq:EL2}
\end{equation}
are, in general, a system of fourth-order ordinary differential equations. Following Ostrogradsky~\cite{Ostrogradsky:1850,Woodard:2015zca}, we introduce the coordinates
\begin{equation}
Q_i=x_i\,,\qquad V_i=\dot{x}_i\,,
\label{eq:OstQ}
\end{equation}
and the conjugate momenta
\begin{equation}
P_i=\pd{L}{\dot{x}_i}-\dd{}{t}\pd{L}{\ddot{x}_i}\,,\qquad \Pi_i=\pd{L}{\ddot{x}_i}\,.
\label{eq:OstP}
\end{equation}
If the Lagrangian is regular, i.e.\ if $\det\big(\partial^2L/\partial\ddot{x}_i\partial\ddot{x}_j\big)\neq0$, the definition of $\Pi_i$ in \eqref{eq:OstP} can be solved for the accelerations, $\ddot{x}_i=\ddot{x}_i(Q,V,\Pi,t)$, and the Ostrogradsky Hamiltonian is
\begin{equation}
H(Q_i,V_i,P_i,\Pi_i,t)=P_iV_i+\Pi_i\ddot{x}_i-L\,.
\label{eq:OstH}
\end{equation}
The Hamilton equations
\begin{equation}
\begin{gathered}
\dot{Q}_i=\pd{H}{P_i}=V_i\,,\qquad \dot{V}_i=\pd{H}{\Pi_i}=\ddot{x}_i\,,\\
\dot{P}_i=-\pd{H}{Q_i}\,,\qquad \dot{\Pi}_i=-\pd{H}{V_i}\,,
\end{gathered}
\label{eq:Hameqs}
\end{equation}
reproduce the definitions \eqref{eq:OstQ}-\eqref{eq:OstP} and the Euler-Lagrange equations \eqref{eq:EL2}. Note that $H$ is linear in $P_i$, which is the origin of the Ostrogradsky instability.

The Hamilton equations \eqref{eq:Hameqs} follow from Hamilton's principle: the physical trajectory makes the line integral
\begin{equation}
\int_C\big(P_i\,\mathrm{d}Q_i+\Pi_i\,\mathrm{d}V_i-H\,\mathrm{d}t\big)
\label{eq:action}
\end{equation}
stationary with respect to variations of the curve $C$ in the extended phase space that keep $Q_i$, $V_i$ and $t$ fixed at the endpoints. The first two of Eqs.~\eqref{eq:Hameqs} in particular guarantee that on a solution $V_i$ is indeed the velocity of $Q_i$.

\subsection{Point transformations of the extended configuration space}

We now consider an arbitrary invertible point transformation of the extended configuration space,
\begin{equation}
Q_i'=Q_i'(Q_j,t)\,,\qquad t'=t'(Q_j,t)\,,
\label{eq:pointtr}
\end{equation}
which, in the Lagrangian language, corresponds to $x_i'=x_i'(x_j,t)$, $t'=t'(x_j,t)$. Since in the new variables the Hamilton equations must again imply $V_i'=\mathrm{d}Q_i'/\mathrm{d}t'$, the transformation of the velocities is not free but is fixed by the prolongation of \eqref{eq:pointtr},
\begin{equation}
V_i'=\dd{Q_i'}{t'}=\frac{\mathrm{d}Q_i'/\mathrm{d}t}{\mathrm{d}t'/\mathrm{d}t}
=\frac{\displaystyle\pd{Q_i'}{t}+V_j\pd{Q_i'}{Q_j}}{\displaystyle\pd{t'}{t}+V_j\pd{t'}{Q_j}}\,.
\label{eq:Vprime}
\end{equation}
Here we used that, since $\dot{Q}_j=V_j$, the time derivative of any function $f(Q_j,t)$ is $\mathrm{d}f/\mathrm{d}t=\partial f/\partial t+V_j\,\partial f/\partial Q_j$. Hence $V_i'$ is a function of $(Q_j,V_j,t)$.

The value of the integral \eqref{eq:action} does not change if we perform the transformation \eqref{eq:pointtr}-\eqref{eq:Vprime} and, at the same time, replace $H$, $P_i$, $\Pi_i$ by new quantities $H'$, $P_i'$, $\Pi_i'$ such that
\begin{equation}
\begin{split}
&P_i\,\mathrm{d}Q_i+\Pi_i\,\mathrm{d}V_i-H\,\mathrm{d}t\\
&\quad=P_i'\,\mathrm{d}Q_i'+\Pi_i'\,\mathrm{d}V_i'-H'\,\mathrm{d}t'+\mathrm{d}F\,.
\end{split}
\label{eq:oneform}
\end{equation}
Here $F(Q_j,V_j,t)$ is an arbitrary function. Since $Q_i$, $V_i$ and $t$ are fixed at the endpoints, the term $\mathrm{d}F$ only adds to \eqref{eq:action} a constant that is the same for all admissible curves, and therefore does not modify the equations of motion. Using \eqref{eq:pointtr} and \eqref{eq:Vprime}, the right-hand side of \eqref{eq:oneform} can be written as
\begin{equation}
\begin{split}
&P_i'\left(\pd{Q_i'}{Q_j}\mathrm{d}Q_j+\pd{Q_i'}{t}\mathrm{d}t\right)\\
&+\Pi_i'\left(\pd{V_i'}{Q_j}\mathrm{d}Q_j+\pd{V_i'}{V_j}\mathrm{d}V_j+\pd{V_i'}{t}\mathrm{d}t\right)\\
&-H'\left(\pd{t'}{Q_j}\mathrm{d}Q_j+\pd{t'}{t}\mathrm{d}t\right)\\
&+\pd{F}{Q_j}\mathrm{d}Q_j+\pd{F}{V_j}\mathrm{d}V_j+\pd{F}{t}\mathrm{d}t\,.
\end{split}
\end{equation}
Comparing the coefficients of $\mathrm{d}Q_j$, $\mathrm{d}V_j$ and $\mathrm{d}t$ with the left-hand side of \eqref{eq:oneform} we obtain
\begin{align}
P_j&=P_i'\pd{Q_i'}{Q_j}+\Pi_i'\pd{V_i'}{Q_j}-H'\pd{t'}{Q_j}+\pd{F}{Q_j}\,,\label{eq:Ptr}\\
\Pi_j&=\Pi_i'\pd{V_i'}{V_j}+\pd{F}{V_j}\,,\label{eq:Pitr}\\
H&=\pd{t'}{t}H'-P_i'\pd{Q_i'}{t}-\Pi_i'\pd{V_i'}{t}-\pd{F}{t}\,.\label{eq:Htr}
\end{align}
Equations \eqref{eq:Ptr}-\eqref{eq:Pitr} form a linear system for $P_i'$ and $\Pi_i'$, which can be solved since the transformation is invertible; Eq.~\eqref{eq:Htr} then gives $H'$.

These formulas are the higher-order analogue of the ones derived in Ref.~\cite{TorresdelCastillo:2025}. As in the first-order case, and in contrast with canonical transformations, the transformation of the momenta $P_j$ depends on the Hamiltonian whenever $t'$ depends on the coordinates. The new feature is the presence of the pair $(V_i,\Pi_i)$: the velocities transform non-linearly according to \eqref{eq:Vprime}, while the momenta $\Pi_i$ conjugate to them transform with the Jacobian $\partial V_i'/\partial V_j$, up to the gauge term $\partial F/\partial V_j$. Interchanging the primed and unprimed quantities in \eqref{eq:Ptr}-\eqref{eq:Htr}, and replacing $F$ by $-F$, we obtain the equivalent expressions
\begin{align}
P_j'&=P_i\pd{Q_i}{Q_j'}+\Pi_i\pd{V_i}{Q_j'}-H\pd{t}{Q_j'}-\pd{F}{Q_j'}\,,\label{eq:Ptrinv}\\
\Pi_j'&=\Pi_i\pd{V_i}{V_j'}-\pd{F}{V_j'}\,,\label{eq:Pitrinv}\\
H'&=\pd{t}{t'}H-P_i\pd{Q_i}{t'}-\Pi_i\pd{V_i}{t'}+\pd{F}{t'}\,,\label{eq:Htrinv}
\end{align}
where the partial derivatives with respect to a primed variable are taken with the other primed variables held fixed.

\section{Variational symmetries of the Ostrogradsky Hamiltonian}
\label{sec:symm}

\subsection{Determining equation}

The transformation \eqref{eq:pointtr} preserves the form of the Hamilton equations defined by $H$ if the new Hamiltonian is the same function of the new variables as the old Hamiltonian is of the old ones, $H'(Q_i,V_i,P_i,\Pi_i,t)=H(Q_i,V_i,P_i,\Pi_i,t)$. By Eq.~\eqref{eq:Htr}, this means that
\begin{equation}
\begin{split}
H(Q_i,V_i,P_i,\Pi_i,t)={}&\pd{t'}{t}H(Q_i',V_i',P_i',\Pi_i',t')\\
&-P_i'\pd{Q_i'}{t}-\Pi_i'\pd{V_i'}{t}-\pd{F}{t}
\end{split}
\label{eq:invariance}
\end{equation}
for some function $F(Q_j,V_j,t)$, with $P_i'$ and $\Pi_i'$ given by \eqref{eq:Ptr}-\eqref{eq:Pitr}. Following Ref.~\cite{TorresdelCastillo:2025}, we call transformations satisfying \eqref{eq:invariance} \emph{variational symmetries} of $H$.

Consider now a one-parameter family of such transformations, $Q_i'=Q_i'(Q_j,t,s)$, $t'=t'(Q_j,t,s)$, $F=F(Q_j,V_j,t,s)$, reducing to the identity (with $F=0$) at $s=0$, and define the infinitesimal generators
\begin{equation}
\begin{gathered}
\eta_i(Q_j,t)\equiv\pd{Q_i'}{s}\bigg|_{s=0},\qquad
\xi(Q_j,t)\equiv\pd{t'}{s}\bigg|_{s=0},\\
G(Q_j,V_j,t)\equiv\pd{F}{s}\bigg|_{s=0}.
\end{gathered}
\label{eq:generators}
\end{equation}
Differentiating \eqref{eq:Vprime} with respect to $s$ at $s=0$, the velocities transform infinitesimally as $V_i'=V_i+\zeta_i\,s+O(s^2)$ with
\begin{equation}
\begin{split}
\zeta_i(Q_j,V_j,t)&=\dd{\eta_i}{t}-V_i\,\dd{\xi}{t}\\
&=\pd{\eta_i}{t}+V_j\pd{\eta_i}{Q_j}-V_i\left(\pd{\xi}{t}+V_j\pd{\xi}{Q_j}\right),
\end{split}
\label{eq:zeta}
\end{equation}
which is the familiar first prolongation of the vector field $\xi\,\partial_t+\eta_i\,\partial_{Q_i}$. Note that $\zeta_i$ is at most cubic in the velocities.

Taking the derivative of Eqs.~\eqref{eq:Ptr} and \eqref{eq:Pitr} with respect to $s$ at $s=0$, and using that at $s=0$ the transformation is the identity, we obtain the infinitesimal change of the momenta,
\begin{align}
\pd{P_j'}{s}\bigg|_{s=0}&=-P_i\pd{\eta_i}{Q_j}-\Pi_i\pd{\zeta_i}{Q_j}+H\pd{\xi}{Q_j}-\pd{G}{Q_j}\,,\label{eq:dP}\\
\pd{\Pi_j'}{s}\bigg|_{s=0}&=-\Pi_i\pd{\zeta_i}{V_j}-\pd{G}{V_j}\,.\label{eq:dPi}
\end{align}
Differentiating now both sides of \eqref{eq:invariance} with respect to $s$ at $s=0$ and substituting \eqref{eq:dP}-\eqref{eq:dPi}, we arrive at
\end{multicols}
\begin{wequation}
\begin{split}
0={}&\pd{\xi}{t}H+\pd{H}{Q_i}\eta_i+\pd{H}{V_i}\zeta_i+\pd{H}{t}\xi
+\pd{H}{P_i}\left(-P_j\pd{\eta_j}{Q_i}-\Pi_j\pd{\zeta_j}{Q_i}+H\pd{\xi}{Q_i}-\pd{G}{Q_i}\right)\\
&+\pd{H}{\Pi_i}\left(-\Pi_j\pd{\zeta_j}{V_i}-\pd{G}{V_i}\right)
-P_i\pd{\eta_i}{t}-\Pi_i\pd{\zeta_i}{t}-\pd{G}{t}\,.
\end{split}
\label{eq:determining}
\end{wequation}
\begin{multicols}{2}

For a given Hamiltonian, Eq.~\eqref{eq:determining} must hold identically in the $4n+1$ independent variables $(Q_i,V_i,P_i,\Pi_i,t)$. It is a linear equation for the $n+1$ functions $\eta_i$, $\xi$ of $(Q_j,t)$ and for the gauge function $G$ of $(Q_j,V_j,t)$. Since $H$ is a known function of the momenta, while $\eta_i$, $\xi$ and $G$ do not depend on them, Eq.~\eqref{eq:determining} splits into a system of simpler equations obtained by setting to zero the coefficients of the different powers of $P_i$ and $\Pi_i$. This system is overdetermined and can usually be solved explicitly.

\subsection{Constants of motion}

If the Hamilton equations \eqref{eq:Hameqs} hold, we can replace $\partial H / \partial P_i$, $\partial H / \partial \Pi_i$, $\partial H/ \partial Q_i$ and $\partial H / \partial V_i$ in \eqref{eq:determining} by $\dot{Q}_i$, $\dot{V}_i$, $-\dot{P}_i$ and $- \dot{\Pi}_i$, respectively, and use $\mathrm{d}H /\mathrm{d}t = \partial H / \partial t$. Collecting terms, Eq.~\eqref{eq:determining} becomes
\begin{equation}\label{eq:conslaw}
\frac{\mathrm{d}}{\mathrm{d}t}\left(\xi H - P_i \eta_i - \Pi_i \zeta_i - G \right) = 0\,.
\end{equation}
Therefore, with each one-parameter group of variational symmetries of the Ostrogradsky Hamiltonian there is associated the constant of motion
\begin{equation}\label{eq:integral}
I = \xi H - P_i \eta_i - \Pi_i \zeta_i - G\,.
\end{equation}
This is the higher-order analogue of the result of Ref.~\cite{TorresdelCastillo:2025}; the new ingredient is the term $- \Pi_i \zeta_i$ coming from the transformation of the velocities.

Since Hamilton's equations express $\dot{Q}_i$, $\dot{V}_i$, $\dot{P}_i$, $\dot{\Pi}_i$ as functions of $(Q, V, P, \Pi, t)$, the steps leading from \eqref{eq:determining} to \eqref{eq:conslaw} can be reversed. In other words, the determining equation \eqref{eq:determining} is equivalent to the requirement that $\mathrm{d}I / \mathrm{d}t$, computed with the help of the Hamilton equations, vanish identically in $(Q_i, V_i, P_i, \Pi_i, t)$, with $I$ of the form \eqref{eq:integral}. In practice this is often the most efficient way of writing the determining equations, and it is the form we use in the examples below.

\subsection{Comparison with the Lagrangian approach}

It is instructive to express the constant of motion \eqref{eq:integral} in terms of the Lagrangian variables. Using \eqref{eq:OstP}, \eqref{eq:OstH} and \eqref{eq:zeta}, we find
\begin{equation}\label{eq:Ilagr}
\begin{split}
I = - \bigg[& \xi L + (\eta_i - \dot{x}_i \xi) \left( \frac{\partial L}{\partial \dot{x}_i} - \frac{\mathrm{d}}{\mathrm{d}t}  \frac{\partial  L}{\partial \ddot{x}_i} \right)\\
&+ \frac{\mathrm{d}(\eta_i - \dot{x}_i \xi)}{\mathrm{d}t} \frac{\partial  L}{\partial  \ddot{x}_i} + G \bigg].
\end{split}
\end{equation}
Up to an overall sign this is the constant of motion obtained in Ref.~\cite{Coban:2021} from the Lagrangian condition $L(x',\mathrm{d}x'/\mathrm{d}t',\mathrm{d}^2x'/\mathrm{d}t'^2,t')\,\mathrm{d}t'/\mathrm{d}t=L+\mathrm{d}F_L/\mathrm{d}t$. The relative sign of $G$ reflects the different conventions: since the one-form in \eqref{eq:action} reduces to $L\,\mathrm{d}t$ on solutions, Eq.~\eqref{eq:oneform} corresponds to $L\,\mathrm{d}t=L'\,\mathrm{d}t'+\mathrm{d}F$, so that $F=-F_L$ and $G=-G_L$. Hence the variational symmetries found in the Hamiltonian and in the Lagrangian formalism lead to the same constants of motion. The Hamiltonian version, however, has two practical advantages: the transformation laws \eqref{eq:Ptr}-\eqref{eq:Htr} show explicitly how the Ostrogradsky variables change, and the constants of motion come out directly as functions on phase space.

\section{Examples}\label{sec:examples}

\subsection{Spinning particle}\label{sec:spinning}

As a first example we consider the classical spinning particle~\cite{Crasmareanu:2000}, described in one dimension by the Lagrangian (we set the mass and the frequency equal to one)
\begin{equation}\label{eq:Lspin}
L = \frac{1}{2}(\ddot{x}^2 - \dot{x}^2)\,,
\end{equation}
whose Euler-Lagrange equation is $x^{(4)} + \ddot{x} = 0$. The Ostrogradsky variables \eqref{eq:OstQ}-\eqref{eq:OstP} are
\begin{equation}\label{eq:spinvars}
Q = x \, ,
\quad
V = \dot{x} \, ,
\quad
P = - \dot{x} - x^{(3)} \, ,
\quad
\Pi = \ddot{x} \, ,
\end{equation}
and the Hamiltonian \eqref{eq:OstH} is
\begin{equation}\label{eq:Hspin}
H = PV + \frac{1}{2}\Pi^2 + \frac{1}{2} V^2\,.
\end{equation}
The Hamilton equations read
\begin{equation}\label{eq:spinHameqs}
\dot{Q} = V \, ,
\quad
\dot{V} = \Pi \, ,
\quad
\dot{P} = 0 \, ,
\quad
\dot{\Pi} = -P-V\,.
\end{equation}

We look for variational symmetries generated by $\eta(Q,t)$ and $\xi(Q,t)$, with $\zeta = \mathrm{d}\eta/\mathrm{d}t - V\, \mathrm{d}\xi/\mathrm{d}t$ given by \eqref{eq:zeta}. Differentiating $I = \xi H - P \eta - \Pi \zeta - G$ with respect to time, and using \eqref{eq:spinHameqs} together with $\mathrm{d}H/\mathrm{d}t = 0$, the condition $\mathrm{d}I /\mathrm{d}t = 0$ reads
\begin{equation}\label{eq:spindIdt}
H \dd{\xi}{t} - P \dd{\eta}{t} + (P + V)\zeta - \Pi\, \dd{\zeta}{t} - \dd{G}{t} = 0\,.
\end{equation}
Substituting \eqref{eq:zeta} and \eqref{eq:Hspin}, the terms containing $P$ cancel identically, since $PV\,\mathrm{d}\xi/\mathrm{d}t-P\,\mathrm{d}\eta/\mathrm{d}t+P(\mathrm{d}\eta/\mathrm{d}t-V\,\mathrm{d}\xi/\mathrm{d}t)=0$. Since $\zeta$ and $G$ depend on $(Q,V,t)$ and $\dot{V}=\Pi$, their time derivatives are
\begin{equation}
\mathrm{d}f/\mathrm{d}t = \partial f/\partial t + V\,\partial f/\partial Q + \Pi\, 
\partial f/ \partial V,   
\end{equation}
and we are left with
\begin{equation}\label{eq:spindet}
\begin{split}
&V \dd{\eta}{t} + \frac{1}{2} (\Pi^2 - V^2) \dd{\xi}{t} - \Pi \left( \pd{\zeta}{t} + V\pd{\zeta}{Q} + \Pi \frac{\partial \zeta}{\partial V} \right)\\
&\qquad = \pd{G}{t} + V\pd{G}{Q} + \Pi \frac{\partial G}{\partial V}\,.
\end{split}
\end{equation}
This equation must hold for all values of $Q$, $V$, $\Pi$ and $t$. Since $\eta$, $\xi$ and $G$ do not depend on $\Pi$, the coefficients of $\Pi^2$, $\Pi$ and $\Pi^0$ must vanish separately, which gives
\begin{align}
\label{eq:spinPi2}
&\frac{\partial \eta}{\partial Q} - \frac{3}{2} \frac{\partial \xi}{\partial t} - \frac{5}{2}V\frac{\partial \xi}{\partial Q} = 0\,,
\\
&\frac{\partial G}{\partial V} =
- \bigg(
\frac{\partial^2 \eta}{\partial t^2} + 2V \frac{\partial^2 \eta}{\partial t \partial Q} + V^2 \frac{\partial^2 \eta}{\partial Q^2}\nonumber\\*
&\qquad - V \frac{\partial^2 \xi}{\partial t^2} - 2V^2 \frac{\partial^2 \xi}{\partial t \partial Q} - V^3 \frac{\partial^2 \xi}{\partial Q^2}
\bigg),
\label{eq:spinPi1}
\\
&\frac{\partial G}{\partial t} + V \frac{\partial G}{\partial Q} =
V \frac{\partial \eta}{\partial t} + V^2 \frac{\partial \eta}{\partial Q}\nonumber\\*
&\qquad - \frac{1}{2} V^2 \frac{\partial \xi}{\partial t} - \frac{1}{2} V^3 \frac{\partial \xi}{\partial Q}\,.
\label{eq:spinPi0}
\end{align}
Since $\eta$ and $\xi$ do not depend on $V$, Eq.~\eqref{eq:spinPi2} implies that $\xi$ is a function of $t$ only and that
\begin{equation}\label{eq:spineta}
\eta = \frac{3}{2}Q\dot{\xi} + A(t)\,,
\end{equation}
where $A(t)$ is an arbitrary function and the dot denotes the derivative with respect to $t$. Substituting \eqref{eq:spineta} into \eqref{eq:spinPi1}-\eqref{eq:spinPi0} gives
\begin{align}
\frac{\partial G}{\partial V} &= -2 V \ddot{\xi} - \frac{3}{2} Q \xi^{(3)} - \ddot{A}\,,
\\
\frac{\partial G}{\partial t} + V \frac{\partial G}{\partial Q} &= V^2 \dot{\xi} + \frac{3}{2} QV\ddot{\xi} + V \dot{A}\,.
\end{align}
The first of these equations is integrated as $G = -V^2 \ddot{\xi} - \frac{3}{2}QV \xi^{(3)} - V \ddot{A} + K(Q, t)$, and substituting this expression into the second one and comparing the coefficients of the powers of $V$ we find
\begin{equation}
\begin{gathered}
2 \dot{\xi} + 5 \xi^{(3)} = 0\, ,\\
\frac{\partial K}{\partial Q} = \frac{3}{2}Q\left( \ddot{\xi} + \xi^{(4)} \right) + \dot{A} + A^{(3)} \, ,
\qquad
\frac{\partial K}{\partial t} = 0\,.
\end{gathered}
\end{equation}
The last two equations are compatible only if $\xi^{(3)} + \xi^{(5)} = 0$ and $\ddot{A}+ A^{(4)} = 0$. Differentiating the first equation twice and combining it with $\xi^{(3)} + \xi^{(5)} = 0$ we obtain $\xi^{(3)} = 0$, and hence $\dot{\xi} = 0$. Therefore
\begin{equation}\label{eq:spinsol}
\begin{gathered}
\xi = c_1 \,,
\qquad
\eta = A = c_2 \sin{t} + c_3 \cos{t} + c_4 t + c_5 \,,\\
G = c_2 V \sin{t} + c_3 V \cos{t} + c_4 Q \, ,
\end{gathered}
\end{equation}
where $c_1, \dots, c_5$ are arbitrary constants (an additive constant in $G$ has been dropped).

Substituting \eqref{eq:spinsol} into \eqref{eq:integral}, with $\zeta= \dot{A}$, and taking each constant in turn, we obtain the five symmetry generators $\Gamma=\xi\,\partial_t+\eta\,\partial_Q$,
\begin{equation}
\begin{gathered}
\Gamma_1 = \partial_t\,,\quad \Gamma_2 = \sin t\,\partial_Q\,,\quad \Gamma_3 = \cos t\,\partial_Q\,,\\
\Gamma_4 = t\,\partial_Q\,,\quad \Gamma_5 = \partial_Q\,,
\end{gathered}
\label{eq:spinGammas}
\end{equation}
and the corresponding constants of motion, where for convenience we have fixed the overall sign of each:
\begin{align}
\label{eq:spinI1}
I_1 &= PV + \tfrac{1}{2}\Pi^2 + \tfrac{1}{2}V^2\,,\\
I_2 &= \Pi\cos t + (P+V)\sin t\,,\\
I_3 &= \Pi \sin t - (P+V)\cos t\,,\\
I_4 &= Q + \Pi + tP\,,\qquad
I_5 = P\,.\label{eq:spinI5}
\end{align}
The conservation of each of these quantities is readily verified with the help of \eqref{eq:spinHameqs}. In terms of the Lagrangian variables, using \eqref{eq:spinvars}, they become $I_1=\tfrac{1}{2}\ddot{x}^2-\tfrac{1}{2}\dot{x}^2-\dot{x}x^{(3)}$, $I_2=\ddot{x}\cos t-x^{(3)}\sin t$, $I_3=\ddot{x}\sin t+x^{(3)}\cos t$, $I_4=x+\ddot{x}-t(\dot{x}+x^{(3)})$ and $I_5=-(\dot{x}+x^{(3)})$, in agreement, up to normalisation, with the results of Ref.~\cite{Coban:2021}.

In the two-dimensional case, $L=\tfrac{1}{2}(\ddot{x}^2-\dot{x}^2+\ddot{y}^2-\dot{y}^2)$, the same procedure gives, in addition to the generators above for each coordinate, the rotation generator $\Gamma_6=x\,\partial_y-y\,\partial_x$, for which $\eta_x=-Q_y$, $\eta_y=Q_x$, $\zeta_x=-V_y$, $\zeta_y=V_x$ and $G=0$. The associated constant of motion,
\begin{equation}
I_6=Q_xP_y-Q_yP_x+V_x\Pi_y-V_y\Pi_x\,,
\end{equation}
is the total angular momentum, which in the Ostrogradsky phase space receives contributions from both pairs of canonical variables.

\subsection{Higher-derivative harmonic oscillator}\label{sec:osc}

As a second example we consider the higher-derivative harmonic oscillator
\begin{equation}\label{eq:Losc}
L = \frac{1}{2}(\ddot{x}^2 - x^2)\,,
\end{equation}
which has been studied as a toy model of higher-derivative theories in Refs.~\cite{Smilga:2005gb,Boulanger:2018tvl}. Its Euler-Lagrange equation is $x^{(4)} - x = 0$. The Ostrogradsky variables are
\begin{equation}\label{eq:oscvars}
Q = x \, ,
\quad
V = \dot{x} \, ,
\quad
P = - x^{(3)} \, ,
\quad
\Pi = \ddot{x} \, ,
\end{equation}
and the Hamiltonian is
\begin{equation}\label{eq:Hosc}
H = PV + \frac{1}{2}\Pi^2 + \frac{1}{2} Q^2\,,
\end{equation}
which, being linear in $P$, is unbounded from below, as is typical of Ostrogradsky Hamiltonians. The Hamilton equations read
\begin{equation}\label{eq:oscHameqs}
\dot{Q} = V \, ,
\quad
\dot{V} = \Pi \, ,
\quad
\dot{P} = -Q \, ,
\quad
\dot{\Pi} = -P\,.
\end{equation}
Proceeding as in Sec.~\ref{sec:spinning}, the condition $\mathrm{d}I/\mathrm{d}t=0$ for $I = \xi H - P \eta - \Pi \zeta - G$ becomes
\begin{equation}
H \dd{\xi}{t} + Q\eta - P \dd{\eta}{t} + P\zeta - \Pi\, \dd{\zeta}{t} - \dd{G}{t} = 0\,,
\end{equation}
and, after the cancellation of the terms containing $P$,
\begin{equation}\label{eq:oscdet}
\begin{split}
&\frac{1}{2} (\Pi^2 + Q^2) \dd{\xi}{t} + Q\eta - \Pi \left( \pd{\zeta}{t} + V\pd{\zeta}{Q} + \Pi \frac{\partial \zeta}{\partial V} \right)\\
&\qquad = \pd{G}{t} + V\pd{G}{Q} + \Pi \frac{\partial G}{\partial V}\,.
\end{split}
\end{equation}
The terms containing $\Pi^2$ and $\Pi$ are the same as in Eq.~\eqref{eq:spindet}, so the coefficients of $\Pi^2$ and $\Pi$ again lead to Eqs.~\eqref{eq:spinPi2} and \eqref{eq:spinPi1}. Hence $\xi=\xi(t)$, $\eta = \frac{3}{2}Q\dot{\xi} + A(t)$ and
\begin{equation}
G = -V^2 \ddot{\xi} - \frac{3}{2}QV \xi^{(3)} - V \ddot{A} + K(Q, t)\,.
\end{equation}
The terms independent of $\Pi$ give $\partial G/\partial t + V\,\partial G/\partial Q = \frac{1}{2}Q^2\dot{\xi} + Q\eta = 2Q^2\dot{\xi} + QA$. Comparing the coefficients of the powers of $V$ we find
\begin{equation}
\xi^{(3)} = 0\, ,
\quad
\frac{\partial K}{\partial Q} = A^{(3)} \, ,
\quad
\frac{\partial K}{\partial t} = 2Q^2\dot{\xi} + QA\,.
\end{equation}
The last two equations are compatible only if $\dot{\xi}=0$ and $A^{(4)} = A$. Therefore
\begin{equation}\label{eq:oscsol}
\begin{gathered}
\xi = c_1 \,,
\qquad
G = QA^{(3)} - V\ddot{A} \, ,\\
\eta = A = c_2 e^{t} + c_3 e^{-t} + c_4 \cos{t} + c_5 \sin{t} \,,
\end{gathered}
\end{equation}
which agrees with the result of Ref.~\cite{Coban:2021} after the replacement $G\to-G_L$. Note that, in contrast with the spinning particle, the potential term breaks the invariance under translations of $x$. Substituting \eqref{eq:oscsol} into \eqref{eq:integral}, we obtain the symmetry generators
\begin{equation}
\begin{gathered}
\Gamma_1 = \partial_t\,,\quad \Gamma_2 = e^{t}\,\partial_Q\,,\quad \Gamma_3 = e^{-t}\,\partial_Q\,,\\
\Gamma_4 = \cos t\,\partial_Q\,,\quad \Gamma_5 = \sin t\,\partial_Q\,,
\end{gathered}
\label{eq:oscGammas}
\end{equation}
and the constants of motion
\begin{align}
\label{eq:oscI1}
I_1 &= PV + \tfrac{1}{2}\Pi^2 + \tfrac{1}{2}Q^2\,,\\
I_2 &= (Q - V + \Pi + P)\,e^{t}\,,\\
I_3 &= (Q + V + \Pi - P)\,e^{-t}\,,\\
I_4 &= (P + V)\cos t + (Q - \Pi)\sin t\,,\\
\label{eq:oscI5}
I_5 &= (P + V)\sin t - (Q - \Pi)\cos t\,.
\end{align}
In terms of the Lagrangian variables, $I_1=\frac{1}{2}\ddot{x}^2+\frac{1}{2}x^2-\dot{x}x^{(3)}$, $I_2=(x-\dot{x}+\ddot{x}-x^{(3)})e^{t}$, $I_3=(x+\dot{x}+\ddot{x}+x^{(3)})e^{-t}$, $I_4=(\dot{x}-x^{(3)})\cos t+(x-\ddot{x})\sin t$ and $I_5=(\dot{x}-x^{(3)})\sin t-(x-\ddot{x})\cos t$, in agreement, up to normalisation, with Ref.~\cite{Coban:2021}. Since the phase space is four-dimensional, the four time-dependent constants $I_2,\dots,I_5$ determine the general solution algebraically; for instance,
\begin{equation}
Q = \frac{1}{4}\left(I_2\,e^{-t} + I_3\,e^{t}\right) + \frac{1}{2}\left(I_4\sin t - I_5\cos t\right).
\end{equation}

\subsection{A non-linear example with conformal symmetry}\label{sec:illustr}

As an example with non-linear equations of motion, consider the Lagrangian~\cite{Coban:2021}
\begin{equation}\label{eq:Lill}
L = \dot{x}^4 + 3x^2\ddot{x}^2\,,
\end{equation}
whose Euler-Lagrange equation is
\begin{equation}\label{eq:illEL}
3\ddot{x}^2 + 4\dot{x}x^{(3)} + x\,x^{(4)} = 0\,.
\end{equation}
Since $\partial^2L/\partial\ddot{x}^2 = 6x^2$, the Lagrangian is regular away from $x=0$, and we restrict to this region. The Ostrogradsky variables are
\begin{equation}\label{eq:illvars}
\begin{gathered}
Q = x \, ,
\qquad
V = \dot{x} \, ,
\qquad
\Pi = 6x^2\ddot{x} \, ,\\
P = 4\dot{x}^3 - 12x\dot{x}\ddot{x} - 6x^2x^{(3)} \, ,
\end{gathered}
\end{equation}
so that $\ddot{x} = \Pi/(6Q^2)$, and the Hamiltonian \eqref{eq:OstH} is
\begin{equation}\label{eq:Hill}
H = PV + \frac{\Pi^2}{12Q^2} - V^4\,.
\end{equation}
The Hamilton equations read
\begin{equation}\label{eq:illHameqs}
\begin{gathered}
\dot{Q} = V \, ,
\qquad
\dot{V} = \frac{\Pi}{6Q^2} \, ,\\
\dot{P} = \frac{\Pi^2}{6Q^3} \, ,
\qquad
\dot{\Pi} = 4V^3 - P\,.
\end{gathered}
\end{equation}
Using these equations and $\mathrm{d}f/\mathrm{d}t = \partial f/\partial t + V\,\partial f/\partial Q + (\Pi/6Q^2)\,\partial f/\partial V$ for a function $f(Q,V,t)$, the condition $\mathrm{d}I/\mathrm{d}t=0$ for $I = \xi H - P \eta - \Pi \zeta - G$ becomes, after the cancellation of the terms containing $P$,
\begin{equation}\label{eq:illdet}
\begin{split}
&\left(\frac{\Pi^2}{12Q^2} - V^4\right)\dd{\xi}{t} - \frac{\Pi^2}{6Q^3}\,\eta - 4V^3\zeta\\
&\quad- \Pi\left(\pd{\zeta}{t} + V\pd{\zeta}{Q} + \frac{\Pi}{6Q^2}\pd{\zeta}{V}\right)\\
&\qquad = \pd{G}{t} + V\pd{G}{Q} + \frac{\Pi}{6Q^2}\pd{G}{V}\,.
\end{split}
\end{equation}
The coefficient of $\Pi^2$ gives $Q\,\mathrm{d}\xi/\mathrm{d}t - 2\eta - 2Q\,\partial\zeta/\partial V = 0$, that is,
\begin{equation}
3Q\pd{\xi}{t} + 5QV\pd{\xi}{Q} - 2\pd{(Q\eta)}{Q} = 0\,.
\end{equation}
Since $\eta$ and $\xi$ do not depend on $V$, $\xi$ is a function of $t$ only and
\begin{equation}\label{eq:illeta}
\eta = \frac{3}{4}Q\dot{\xi} + \frac{A(t)}{Q}\,,
\end{equation}
where $A(t)$ is an arbitrary function. Then $\zeta = \frac{3}{4}Q\ddot{\xi} - \frac{1}{4}V\dot{\xi} + \dot{A}/Q - VA/Q^2$, and the coefficient of $\Pi$ gives
\begin{equation}
\begin{split}
\pd{G}{V} &= -6Q^2\left(\pd{\zeta}{t} + V\pd{\zeta}{Q}\right)\\
&=-\frac{9}{2}Q^3\xi^{(3)} - 3Q^2V\ddot{\xi} - 6Q\ddot{A}\\
&\quad + 12V\dot{A} - 12\frac{V^2}{Q}A\,,
\end{split}
\end{equation}
which is integrated as
\begin{equation}
\begin{split}
G ={}& -\frac{9}{2}Q^3V\xi^{(3)} - \frac{3}{2}Q^2V^2\ddot{\xi} - 6QV\ddot{A}\\
&+ 6V^2\dot{A} - 4\frac{V^3}{Q}A + K(Q,t)\,.
\end{split}
\end{equation}
Finally, the terms independent of $\Pi$ give
\begin{equation}
\begin{split}
\pd{G}{t} + V\pd{G}{Q} &= -V^4\dot{\xi} - 4V^3\zeta\\
&=-3QV^3\ddot{\xi} - 4\frac{V^3}{Q}\dot{A} + 4\frac{V^4}{Q^2}A\,.
\end{split}
\end{equation}
Substituting the expression for $G$, the terms in $V^4$ and $V^3$ cancel identically, and the coefficients of $V^2$, $V$ and $V^0$ give
\begin{equation}
\xi^{(3)} = 0\, ,
\quad
\frac{\partial K}{\partial Q} = 6QA^{(3)} \, ,
\quad
\frac{\partial K}{\partial t} = 0\,,
\end{equation}
so that $K = 3Q^2A^{(3)}$ (up to an additive constant) and $A^{(4)}=0$. Therefore
\begin{align}
\xi &= c_1t^2 + c_2t + c_3\,,\label{eq:illsol}\\
A &= c_4t^3 + c_5t^2 + c_6t + c_7\,,\\
G &= -\frac{3}{2}Q^2V^2\ddot{\xi} - 6QV\ddot{A} + 6V^2\dot{A}\nonumber\\*
&\quad - 4\frac{V^3}{Q}A + 3Q^2A^{(3)}\,,
\end{align}
in agreement with Ref.~\cite{Coban:2021} after the replacement $G\to-G_L$. Substituting into \eqref{eq:integral} and taking each constant in turn, we obtain seven symmetry generators and the corresponding constants of motion, where for convenience we have changed the overall sign of $I_4,\dots,I_7$:
\end{multicols}
\begin{walignat}{2}
\Gamma_1 &= t^2\partial_t + \tfrac{3}{2}tx\,\partial_x\,, &\qquad I_1 &= t^2H - \tfrac{3}{2}tQP - \Pi\left(\tfrac{3}{2}Q - \tfrac{1}{2}tV\right) + 3Q^2V^2\,,\\
\Gamma_2 &= t\,\partial_t + \tfrac{3}{4}x\,\partial_x\,, & I_2 &= tH - \tfrac{3}{4}QP + \tfrac{1}{4}\Pi V\,,\\
\Gamma_3 &= \partial_t\,, & I_3 &= H\,,\\
\Gamma_4 &= (t^3/x)\,\partial_x\,, & I_4 &= \frac{t^3(P - 4V^3)}{Q} - \frac{t^3\,\Pi V}{Q^2} + \frac{3t^2\,\Pi}{Q} + 18t^2V^2 - 36tQV + 18Q^2\,,\\
\Gamma_5 &= (t^2/x)\,\partial_x\,, & I_5 &= \frac{t^2(P - 4V^3)}{Q} - \frac{t^2\,\Pi V}{Q^2} + \frac{2t\,\Pi}{Q} + 12tV^2 - 12QV\,,\\
\Gamma_6 &= (t/x)\,\partial_x\,, & I_6 &= \frac{t(P - 4V^3)}{Q} - \frac{t\,\Pi V}{Q^2} + \frac{\Pi}{Q} + 6V^2\,,\\
\Gamma_7 &= (1/x)\,\partial_x\,, & I_7 &= \frac{P - 4V^3}{Q} - \frac{\Pi V}{Q^2}\,.
\end{walignat}
\begin{multicols}{2}

The conservation of each of these quantities can be checked directly with the help of \eqref{eq:illHameqs}. The generators $\Gamma_3$, $\Gamma_2$ and $\Gamma_1$ correspond to time translations, dilatations and special conformal transformations, and form an $\mathfrak{sl}(2,\mathbb{R})$ algebra; the dilatation weight $3/4$ of $x$ is the one for which $L\,\mathrm{d}t$ is scale invariant. In terms of the Lagrangian variables, for example, $I_3 = 3\dot{x}^4 + 3x^2\ddot{x}^2 - 12x\dot{x}^2\ddot{x} - 6x^2\dot{x}x^{(3)}$ and $I_7 = -6(3\dot{x}\ddot{x} + xx^{(3)})$; all seven constants coincide, up to constant factors, with those found in Ref.~\cite{Coban:2021}.

\subsection{Free particle with a Chern-Simons-like term}\label{sec:CS}

As a last example in this section we consider a system with two degrees of freedom introduced by Lukierski, Stichel and Zakrzewski~\cite{Lukierski:1997}, with the Lagrangian
\begin{equation}\label{eq:LCS}
L = \frac{\lambda}{2}(\dot{y}\ddot{x} - \dot{x}\ddot{y}) + \frac{m}{2}(\dot{x}^2 + \dot{y}^2) \, ,
\end{equation}
where $m$ is the mass and the parameter $\lambda$ labels the central extension of the planar Galilei algebra~\cite{Lukierski:1997}. The Euler-Lagrange equations are
\begin{equation}\label{eq:CSEL}
m\ddot{x}-\lambda y^{(3)}=0\,,\qquad m\ddot{y}+\lambda x^{(3)}=0\,.
\end{equation}
This Lagrangian is linear in the accelerations, hence degenerate, so the Ostrogradsky construction must be supplemented by the Dirac-Bergmann algorithm~\cite{Dirac:1964,Henneaux:1992}. Writing $Q_x = x$, $Q_y = y$, the Ostrogradsky variables are
\begin{align}
\label{eq:CSvarsx}
V_x&=\dot{x}\,, & P_x&=mV_x-\lambda\ddot{y}\,, & \Pi_x&=\frac{\lambda}{2}V_y\,,
\\
\label{eq:CSvarsy}
V_y&=\dot{y}\,, & P_y&=mV_y+\lambda\ddot{x}\,, & \Pi_y&=-\frac{\lambda}{2}V_x\,.
\end{align}
The expressions for $\Pi_x$ and $\Pi_y$ cannot be solved for the accelerations; instead they give the primary constraints
\begin{equation}\label{eq:CSconstr}
\Phi_x \equiv \Pi_x - \frac{\lambda}{2} V_y \approx 0\, , \quad \Phi_y \equiv \Pi_y + \frac{\lambda}{2} V_x \approx 0 \, ,
\end{equation}
with Poisson bracket $\{ \Phi_x, \Phi_y\} = - \lambda$, so that they are second class. The canonical Hamiltonian \eqref{eq:OstH}, evaluated on the constraint surface, does not depend on the accelerations, and the total Hamiltonian is
\begin{equation}\label{eq:CSH}
\begin{gathered}
H_T = H_c + u_x \Phi_x + u_y \Phi_y \, ,\\
H_c = P_x V_x + P_y V_y - \frac{m}{2} (V_x^2 + V_y^2)\,.
\end{gathered}
\end{equation}
Requiring the constraints to be preserved in time, $\{ \Phi_x, H_T\} \approx 0 \approx \{ \Phi_y, H_T \}$, fixes the Lagrange multipliers,
\begin{equation}\label{eq:CSmult}
u_x = \frac{P_y - m V_y}{\lambda} \, , \quad u_y = \frac{m V_x - P_x}{\lambda} \, ,
\end{equation}
and no further constraints arise. The resulting equations of motion are
\begin{equation} \label{eq:CSHameqs}
\begin{gathered}
\dot{Q}_x=V_x\,,\qquad \dot{V}_x=\frac{P_y-mV_y}{\lambda}\,,
\qquad
\dot{P}_x=0\,,
\\
\dot{Q}_y=V_y\,,
\qquad
\dot{V}_y=\frac{mV_x-P_x}{\lambda}\,,
\qquad
\dot{P}_y=0\,,
\end{gathered}
\end{equation}
which, together with \eqref{eq:CSvarsx}-\eqref{eq:CSvarsy}, are equivalent to \eqref{eq:CSEL}. One also verifies that $H_c$ is conserved.

Because the momenta $\Pi_x$, $\Pi_y$ are not independent variables, the derivation of Sec.~\ref{sec:symm} cannot be applied literally. However, the second-class constraints can be used to eliminate $\Pi_x$ and $\Pi_y$, and the system can be described on the reduced phase space with coordinates $(Q_\alpha,V_\alpha,P_\alpha)$, $\alpha=x,y$, where the one-form \eqref{eq:action} becomes $P_\alpha\,\mathrm{d}Q_\alpha+\tfrac{\lambda}{2}(V_y\,\mathrm{d}V_x-V_x\,\mathrm{d}V_y)-H_c\,\mathrm{d}t$. On this space the same arguments go through, and the candidate constant of motion \eqref{eq:integral} reads
\begin{equation}\label{eq:CSI}
I = \xi H_c - P_x \eta_x - P_y \eta_y - \frac{\lambda}{2}(V_y \zeta_x - V_x \zeta_y) - G \, ,
\end{equation}
where $\eta_{\alpha}$ and $\xi$ are functions of $(Q_x, Q_y, t)$, and $\zeta_{\alpha} = \mathrm{d}\eta_{\alpha}/\mathrm{d}t - V_{\alpha}\, \mathrm{d}\xi/\mathrm{d}t$, with $\mathrm{d}f/\mathrm{d}t = \partial f/\partial t + V_x\, \partial f/\partial Q_x + V_y\, \partial f/\partial Q_y$ for a function $f(Q_x,Q_y,t)$. As explained in Sec.~\ref{sec:symm}, the determining equations are obtained by requiring $\mathrm{d}I / \mathrm{d}t = 0$ identically when the equations of motion \eqref{eq:CSHameqs} are used. Using $\dot{P}_{\alpha} = 0$ and $\mathrm{d}H_c / \mathrm{d}t = 0$ we obtain
\begin{equation}
\begin{split}
&H_c\dd{\xi}{t}-P_\alpha\dd{\eta_\alpha}{t}-\frac{\lambda}{2}\left(U_y\zeta_x-U_x\zeta_y\right)\\
&\quad-\frac{\lambda}{2}\left(V_y\dd{\zeta_x}{t}-V_x\dd{\zeta_y}{t}\right)-\dd{G}{t}=0\,,
\end{split}
\label{eq:CSdIdt}
\end{equation}
where, for a function $f(Q_\alpha,V_\alpha,t)$, $\mathrm{d}f/\mathrm{d}t=\partial f/\partial t+V_\beta\,\partial f/\partial Q_\beta+U_\beta\,\partial f/\partial V_\beta$, and where we introduced $U_x\equiv\dot{V}_x$ and $U_y\equiv\dot{V}_y$, which coincide with $\ddot{x}$ and $\ddot{y}$. It is convenient to use $(Q_\alpha,V_\alpha,U_\alpha,t)$ as independent variables instead of $(Q_\alpha,V_\alpha,P_\alpha,t)$; by \eqref{eq:CSHameqs},
\begin{equation}
\begin{gathered}
P_x=mV_x-\lambda U_y\,,\qquad P_y=mV_y+\lambda U_x\,,\\
H_c=\frac{m}{2}\left(V_x^2+V_y^2\right)+\lambda\left(U_xV_y-U_yV_x\right).
\end{gathered}
\end{equation}
With these substitutions Eq.~\eqref{eq:CSdIdt} is linear in $U_x$ and $U_y$. Setting to zero the coefficients of $U_x$, $U_y$ and the remaining terms we find, after some simplification,
\end{multicols}
\begin{walign}
\pd{G}{V_x}&=\lambda V_y\dd{\xi}{t}-\frac{\lambda}{2}\left[\pd{\eta_y}{t}+V_y\left(\pd{\eta_x}{Q_x}+\pd{\eta_y}{Q_y}\right)\right],\label{eq:CSdet1}\\
\pd{G}{V_y}&=-\lambda V_x\dd{\xi}{t}+\frac{\lambda}{2}\left[\pd{\eta_x}{t}+V_x\left(\pd{\eta_x}{Q_x}+\pd{\eta_y}{Q_y}\right)\right],\label{eq:CSdet2}\\
\pd{G}{t}+V_\beta\pd{G}{Q_\beta}&=\frac{m}{2}\left(V_x^2+V_y^2\right)\dd{\xi}{t}-m\left(V_x\dd{\eta_x}{t}+V_y\dd{\eta_y}{t}\right)\nonumber\\*
&\quad-\frac{\lambda}{2}\left[V_y\left(\pd{\zeta_x}{t}+V_\beta\pd{\zeta_x}{Q_\beta}\right)-V_x\left(\pd{\zeta_y}{t}+V_\beta\pd{\zeta_y}{Q_\beta}\right)\right].\label{eq:CSdet3}
\end{walign}
\begin{multicols}{2}

These equations coincide, after the replacement $G\to-G_L$, with the determining equations obtained in the Lagrangian approach~\cite{Coban:2021}. Their general solution is
\begin{align}
\xi&=c_1\,,\\
\eta_x&=c_2Q_y+c_3\sin\omega t+c_4\cos\omega t+c_5t+c_6\,,\\
\eta_y&=-c_2Q_x-c_3\cos\omega t+c_4\sin\omega t+c_7t+c_8\,,\\
G&=\frac{m}{2}\,c_3\left(V_y\cos\omega t-V_x\sin\omega t\right)\nonumber\\*
&\quad-\frac{m}{2}\,c_4\left(V_x\cos\omega t+V_y\sin\omega t\right)\nonumber\\*
&\quad+c_5\left(\frac{\lambda}{2}V_y-mQ_x\right)-c_7\left(\frac{\lambda}{2}V_x+mQ_y\right),
\end{align}
where $\omega\equiv m/\lambda$ and $c_1,\dots,c_8$ are arbitrary constants. Substituting into \eqref{eq:CSI}, we obtain eight symmetry generators and the associated constants of motion (again with a convenient choice of overall sign):
\end{multicols}
\begin{walignat}{2}
\Gamma_1&=\partial_t\,, &\qquad I_1&=P_xV_x+P_yV_y-\tfrac{m}{2}\left(V_x^2+V_y^2\right),\\
\Gamma_2&=y\,\partial_x-x\,\partial_y\,, & I_2&=Q_xP_y-Q_yP_x-\tfrac{\lambda}{2}\left(V_x^2+V_y^2\right),\\
\Gamma_3&=\sin\omega t\,\partial_x-\cos\omega t\,\partial_y\,, & I_3&=(mV_x-P_x)\sin\omega t+(P_y-mV_y)\cos\omega t\,,\\
\Gamma_4&=\cos\omega t\,\partial_x+\sin\omega t\,\partial_y\,, & I_4&=(mV_x-P_x)\cos\omega t-(P_y-mV_y)\sin\omega t\,,\\
\Gamma_5&=t\,\partial_x\,, & I_5&=tP_x+\lambda V_y-mQ_x\,,\\
\Gamma_6&=\partial_x\,, & I_6&=P_x\,,\\
\Gamma_7&=t\,\partial_y\,, & I_7&=tP_y-\lambda V_x-mQ_y\,,\\
\Gamma_8&=\partial_y\,, & I_8&=P_y\,.
\end{walignat}
\begin{multicols}{2}

$I_1$ is the energy, $I_2$ the angular momentum, $I_6$ and $I_8$ the momenta, and $I_5$ and $I_7$ the Galilean boosts. In terms of the original variables, $I_3=\lambda(\ddot{y}\sin\omega t+\ddot{x}\cos\omega t)$ and $I_4=\lambda(\ddot{y}\cos\omega t-\ddot{x}\sin\omega t)$; they express the fact that, by \eqref{eq:CSEL}, the acceleration vector rotates with constant angular velocity $\omega$. These results agree with those of Ref.~\cite{Coban:2021}.

\section{Transformation of Ostrogradsky variables for an $N$th-order Lagrangian}\label{sec:transfonth}

The construction of the previous sections extends directly to a Lagrangian $L(x_i,\dot{x}_i,\dots,x_i^{(N)},t)$ of order $N$. The Ostrogradsky coordinates and momenta are~\cite{Ostrogradsky:1850,Woodard:2015zca}
\begin{equation}\label{eq:OstN}
Q^j_i = x_i^{(j-1)}\,,
\qquad
P^j_i = \sum_{k = j}^N \left( -\frac{\mathrm{d}}{\mathrm{d}t} \right)^{k-j} \frac{\partial L}{\partial x_i^{(k)}}\,,
\end{equation}
where $i =1, \dots, n $ and $j = 1, \dots, N$. For a regular Lagrangian the Hamiltonian is
\begin{equation}\label{eq:HN}
H=\sum_{j=1}^{N-1}P_i^{j}Q_i^{j+1}+P_i^{N}x_i^{(N)}-L\,,
\end{equation}
with $x_i^{(N)}$ expressed in terms of $(Q^j_i,P^N_i,t)$. For $N=2$ we recover the notation of Sec.~\ref{sec:transfo2nd} with $Q^1=Q$, $Q^2=V$, $P^1=P$ and $P^2=\Pi$.

A point transformation $Q_i^{1\prime}=Q_i^{1\prime}(Q^1_j,t)$, $t'=t'(Q^1_j,t)$ of the extended configuration space is prolonged to the remaining coordinates by $Q_i^{j+1\,\prime}=\mathrm{d}Q_i^{j\prime}/\mathrm{d}t'$, so that $Q_i^{j\prime}$ depends on $(Q^1,\dots,Q^j,t)$. Requiring, as in \eqref{eq:oneform},
\begin{equation}
\sum_{j=1}^{N}P_i^{j}\,\mathrm{d}Q_i^{j}-H\,\mathrm{d}t=\sum_{j=1}^{N}P_i^{j\prime}\,\mathrm{d}Q_i^{j\prime}-H'\,\mathrm{d}t'+\mathrm{d}F\,,
\end{equation}
with $F$ a function of $(Q^1,\dots,Q^N,t)$, we obtain
\begin{align}
P_k^{l}&=\sum_{j=1}^{N}P_i^{j\prime}\pd{Q_i^{j\prime}}{Q_k^{l}}-H'\pd{t'}{Q_k^{l}}+\pd{F}{Q_k^{l}}\,,\label{eq:PtrN}\\
H&=\pd{t'}{t}H'-\sum_{j=1}^{N}P_i^{j\prime}\pd{Q_i^{j\prime}}{t}-\pd{F}{t}\,,\label{eq:HtrN}
\end{align}
where $\partial t'/\partial Q_k^{l}=0$ for $l\geq2$. For $N=2$ these equations reduce to \eqref{eq:Ptr}-\eqref{eq:Htr}.

\section{Variational symmetries for $N$th-order Lagrangians}
\label{hamilnth}

\subsection{Determining equation and constants of motion}

For a one-parameter family of transformations with generators $\eta_i(Q^1,t)$, $\xi(Q^1,t)$ and $G(Q^1,\dots,Q^N,t)$ defined as in \eqref{eq:generators}, the coordinates transform infinitesimally as $Q_i^{j\prime}=Q_i^{j}+\zeta_i^{(j-1)}s+O(s^2)$, where the functions $\zeta_i^{(j)}$ are determined recursively by
\begin{equation}\label{eq:zetaN}
\begin{gathered}
\zeta_i^{(0)}=\eta_i\,,\qquad
\zeta_i^{(j)}=\dd{\zeta_i^{(j-1)}}{t}-Q_i^{j+1}\dd{\xi}{t}\,,\\
j=1,\dots,N-1\,.
\end{gathered}
\end{equation}
Since $\zeta_i^{(j-1)}$ depends only on $(Q^1,\dots,Q^j,t)$ and $\dot{Q}_k^{l}=Q_k^{l+1}$ for $l\leq N-1$, these time derivatives are $\mathrm{d}f/\mathrm{d}t=\partial f/\partial t+\sum_{l=1}^{N-1}Q_k^{l+1}\,\partial f/\partial Q_k^{l}$, so the $\zeta_i^{(j)}$ are functions on phase space. Along a trajectory they coincide with the usual prolongation formula $\zeta_i^{(j)}=\mathrm{d}^j(\eta_i-\dot{x}_i\xi)/\mathrm{d}t^j+x_i^{(j+1)}\xi$.

If the Hamiltonian is form-invariant, $H'=H$, differentiating \eqref{eq:PtrN}-\eqref{eq:HtrN} with respect to $s$ at $s=0$ yields the determining equation
\end{multicols}
\begin{wequation}
\begin{split}
0={}&\pd{\xi}{t}H+\sum_{j=1}^{N}\pd{H}{Q_i^{j}}\zeta_i^{(j-1)}+\pd{H}{t}\xi
+\sum_{l=1}^{N}\pd{H}{P_k^{l}}\left(-\sum_{j=1}^{N}P_i^{j}\pd{\zeta_i^{(j-1)}}{Q_k^{l}}+H\pd{\xi}{Q_k^{l}}-\pd{G}{Q_k^{l}}\right)\\
&-\sum_{j=1}^{N}P_i^{j}\pd{\zeta_i^{(j-1)}}{t}-\pd{G}{t}\,,
\end{split}
\label{eq:determiningN}
\end{wequation}
\vspace{-10pt}
\begin{multicols}{2}
\noindent which reduces to \eqref{eq:determining} for $N=2$. On solutions of the Hamilton equations it becomes
\begin{equation}\label{eq:conslawN}
\frac{\mathrm{d}}{\mathrm{d}t}\left(\xi H-\sum_{j=1}^{N}P_i^{j}\zeta_i^{(j-1)}-G\right)=0\,,
\end{equation}
and, as before, Eq.~\eqref{eq:determiningN} is equivalent to requiring that the time derivative of the quantity in brackets vanish identically on phase space. Using \eqref{eq:HN} and the prolongation formula, the constant of motion can be written as
\begin{equation}
\begin{split}
I={}&-\xi L-G-\sum_{k=1}^{N}\sum_{j=1}^{k}(-1)^{k-j}\\
&\times\frac{\mathrm{d}^{j-1}(\eta_i-\dot{x}_i\xi)}{\mathrm{d}t^{j-1}}\,\frac{\mathrm{d}^{k-j}}{\mathrm{d}t^{k-j}}\pd{L}{x_i^{(k)}}\,,
\end{split}
\end{equation}
which, with $G=-G_L$, reproduces the expression obtained in the Lagrangian formalism~\cite{Coban:2021,Woodard:2015zca}.

\subsection{Example: a third-order Lagrangian}

As an illustration, consider the Lagrangian
\begin{equation}
L=\frac{1}{2}\big(x^{(3)}\big)^{2}\,,
\end{equation}
whose Euler-Lagrange equation is $x^{(6)}=0$. The Ostrogradsky variables \eqref{eq:OstN} are
\begin{equation}
\begin{gathered}
Q^1=x\,,\qquad Q^2=\dot{x}\,,\qquad Q^3=\ddot{x}\,,\\
P^1=x^{(5)}\,,\qquad P^2=-x^{(4)}\,,\qquad P^3=x^{(3)}\,,
\end{gathered}
\end{equation}
and the Hamiltonian is
\begin{equation}
H=P^1Q^2+P^2Q^3+\frac{1}{2}\left(P^3\right)^2\,,
\end{equation}
with the Hamilton equations $\dot{Q}^1=Q^2$, $\dot{Q}^2=Q^3$, $\dot{Q}^3=P^3$, $\dot{P}^1=0$, $\dot{P}^2=-P^1$ and $\dot{P}^3=-P^2$. Solving the determining equation \eqref{eq:determiningN} along the same lines as in Sec.~\ref{sec:spinning} we find
\begin{align}
\xi&=c_1t^2+c_2t+c_3\,,\\
\eta&=5c_1tQ^1+\frac{5}{2}c_2Q^1\nonumber\\*
&\quad+c_4t^5+c_5t^4+c_6t^3+c_7t^2+c_8t+c_9\,,\\
G&=-\frac{9}{2}c_1\left(Q^3\right)^2-c_4\left(60t^2Q^3-120tQ^2+120Q^1\right)\nonumber\\*
&\quad-c_5\left(24tQ^3-24Q^2\right)-6c_6Q^3\,.
\end{align}
The nine generators and the corresponding constants of motion are
\end{multicols}
\begin{walignat}{2}
\Gamma_1&=t^2\partial_t+5tx\,\partial_x\,, &\qquad I_1&=t^2H-5tQ^1P^1-(5Q^1+3tQ^2)P^2-(8Q^2+tQ^3)P^3+\tfrac{9}{2}\left(Q^3\right)^2,\\
\Gamma_2&=t\,\partial_t+\tfrac{5}{2}x\,\partial_x\,, & I_2&=tH-\tfrac{5}{2}Q^1P^1-\tfrac{3}{2}Q^2P^2-\tfrac{1}{2}Q^3P^3\,,\\
\Gamma_3&=\partial_t\,, & I_3&=H\,,\\
\Gamma_4&=t^5\,\partial_x\,, & I_4&=t^5P^1+5t^4P^2+20t^3P^3-60t^2Q^3+120tQ^2-120Q^1\,,\\
\Gamma_5&=t^4\,\partial_x\,, & I_5&=t^4P^1+4t^3P^2+12t^2P^3-24tQ^3+24Q^2\,,\\
\Gamma_6&=t^3\,\partial_x\,, & I_6&=t^3P^1+3t^2P^2+6tP^3-6Q^3\,,\\
\Gamma_7&=t^2\,\partial_x\,, & I_7&=t^2P^1+2tP^2+2P^3\,,\\
\Gamma_8&=t\,\partial_x\,, & I_8&=tP^1+P^2\,,\\
\Gamma_9&=\partial_x\,, & I_9&=P^1\,.
\end{walignat}
\begin{multicols}{2}

Here $\Gamma_1$ and $\Gamma_2$ are the special conformal and scaling transformations, and $\Gamma_4,\dots,\Gamma_9$ shift $x$ by the six independent solutions of $x^{(6)}=0$. For instance, for $\Gamma_2$ the recursion \eqref{eq:zetaN} gives $\zeta^{(1)}=\tfrac{3}{2}Q^2$ and $\zeta^{(2)}=\tfrac{1}{2}Q^3$, and one checks directly from the Hamilton equations that $\mathrm{d}I_2/\mathrm{d}t=H-(P^1Q^2+P^2Q^3+\tfrac{1}{2}(P^3)^2)=0$. Expressed in terms of $x$ and its derivatives, these constants coincide, up to normalisation, with those of Ref.~\cite{Coban:2021}.

\section{Conclusions}
\label{sec:concl}

We have formulated variational symmetries of higher-order Lagrangian systems within the Ostrogradsky Hamiltonian formalism. Allowing arbitrary point transformations of the extended configuration space, prolonged to the Ostrogradsky velocity variables, we derived the transformation laws of the Ostrogradsky momenta and Hamiltonian, Eqs.~\eqref{eq:Ptr}-\eqref{eq:Htr} and \eqref{eq:PtrN}-\eqref{eq:HtrN}. These transformations preserve the form of the Hamilton equations although, in general, they are not canonical. Requiring form-invariance of the Hamiltonian under a one-parameter family of such transformations leads to a linear determining equation for the generators and to an explicit constant of motion, Eqs.~\eqref{eq:integral} and \eqref{eq:conslawN}, which coincides with the one obtained in the Lagrangian approach. The examples show that the method also applies to degenerate Lagrangians once the second-class constraints are taken into account.

Several directions deserve further study. Since the transformations considered here mix time and coordinates and are not canonical, it would be interesting to understand their action on the quantum theory, extending the observation of Ref.~\cite{TorresdelCastillo:2025} that the Schr\"odinger equations of related first-order systems can be mapped onto each other. A systematic treatment of degenerate higher-order Lagrangians with first-class constraints, and the extension of the method to field theories with higher-derivative terms, are other natural continuations.

\section*{Acknowledgments}
The author thanks Ilmar Gahramanov for valuable discussions and guidance.

\end{multicols}

\medline
\begin{multicols}{2}
\bibliographystyle{rmf-style}
\bibliography{references}

@article{Ostrogradsky:1850,
    author  = "Ostrogradsky, M.",
    title   = "{M\'emoires sur les \'equations diff\'erentielles relatives au probl\`eme des isop\'erim\`etres}",
    journal = "Mem. Acad. St. Petersbourg",
    volume  = "6",
    number  = "4",
    pages   = "385--517",
    year    = "1850"
}

@article{Woodard:2015zca,
    author        = "Woodard, R. P.",
    title         = "{Ostrogradsky's theorem on Hamiltonian instability}",
    journal       = "Scholarpedia",
    volume        = "10",
    number        = "8",
    pages         = "32243",
    year          = "2015",
    eprint        = "1506.02210",
    archivePrefix = "arXiv",
    primaryClass  = "hep-th"
}

@article{deLeon:1995,
    author  = "de Le\'on, M. and Mart\'in de Diego, D.",
    title   = "{Symmetries and constants of the motion for higher-order Lagrangian systems}",
    journal = "J. Math. Phys.",
    volume  = "36",
    number  = "8",
    pages   = "4138--4161",
    year    = "1995",
    doi     = "10.1063/1.530952"
}

@article{Ucgun:2018,
    author  = "U{\c{c}}gun, F. {\c{C}}a{\u{g}}atay and Esen, O. and G{\"u}mral, H.",
    title   = "{Reductions of topologically massive gravity I: Hamiltonian analysis of second order degenerate Lagrangians}",
    journal = "J. Math. Phys.",
    volume  = "59",
    number  = "1",
    pages   = "013510",
    year    = "2018",
    doi     = "10.1063/1.5021948"
}

@article{Cruz:2016,
    author  = "Cruz, M. and G\'omez-Cort\'es, R. and Molgado, A. and Rojas, E.",
    title   = "{Hamiltonian analysis for linearly acceleration-dependent Lagrangians}",
    journal = "J. Math. Phys.",
    volume  = "57",
    number  = "6",
    pages   = "062903",
    year    = "2016",
    doi     = "10.1063/1.4954804"
}

@article{Smilga:2005gb,
    author        = "Smilga, A. V.",
    title         = "{Ghost-free higher-derivative theory}",
    journal       = "Phys. Lett. B",
    volume        = "632",
    pages         = "433--438",
    year          = "2006",
    eprint        = "hep-th/0503213",
    archivePrefix = "arXiv",
    doi     = "10.1016/j.physletb.2005.10.014"
}

@article{Boulanger:2018tvl,
    author        = "Boulanger, N. and Buisseret, F. and Dierick, F. and White, O.",
    title         = "{Higher-derivative harmonic oscillators: stability of classical dynamics and adiabatic invariants}",
    journal       = "Eur. Phys. J. C",
    volume        = "79",
    number        = "1",
    pages         = "60",
    year          = "2019",
    eprint        = "1811.07733",
    archivePrefix = "arXiv",
    primaryClass  = "physics.class-ph",
    doi     = "10.1140/epjc/s10052-019-6569-y"
}

@book{Olver:2000,
    author    = "Olver, P. J.",
    title     = "{Applications of Lie groups to differential equations}",
    series    = "Graduate Texts in Mathematics",
    volume    = "107",
    publisher = "Springer",
    address   = "New York",
    edition   = "2nd",
    year      = "2000"
}

@article{TorresdelCastillo:2013,
    author  = "Torres del Castillo, G. F. and Andrade Mir\'on, C. and Bravo Rojas, R. I.",
    title   = "{Variational symmetries of Lagrangians}",
    journal = "Rev. Mex. F\'is. E",
    volume  = "59",
    number  = "2",
    pages   = "140--147",
    year    = "2013"
}

@article{TorresdelCastillo:2017,
    author  = "Torres del Castillo, G. F. and Rubalcava-Garc\'ia, I.",
    title   = "{Variational symmetries as the existence of ignorable coordinates}",
    journal = "Eur. J. Phys.",
    volume  = "38",
    number  = "2",
    pages   = "025002",
    year    = "2017",
    doi     = "10.1088/1361-6404/aa5563"
}

@article{Coban:2021,
    author        = "Coban, E. and Gahramanov, I. and Kosva, D.",
    title         = "{Variational symmetries of Lagrangian systems with second-order derivatives}",
    journal       = "Eur. Phys. J. Plus",
    volume        = "138",
    number        = "7",
    pages         = "605",
    year          = "2023",
    doi           = "10.1140/epjp/s13360-023-04241-5",
    eprint        = "2112.13440",
    archivePrefix = "arXiv",
    primaryClass  = "math-ph"
}

@article{TorresdelCastillo:2025,
    author  = "Torres del Castillo, G. F.",
    title   = "{Variational symmetries in the Hamiltonian formalism}",
    journal = "Rev. Mex. F\'is.",
    volume  = "71",
    number  = "1",
    pages   = "010701",
    year    = "2025",
    doi     = "10.31349/RevMexFis.71.010701"
}

@article{Crasmareanu:2000,
    author  = "Cr\^a\c{s}m\u{a}reanu, M.",
    title   = "{A Noetherian symmetry for 2D spinning particle}",
    journal = "Int. J. Non-Linear Mech.",
    volume  = "35",
    number  = "5",
    pages   = "947--951",
    year    = "2000",
    doi     = "10.1016/S0020-7462(99)00072-4"
}

@article{Lukierski:1997,
    author  = "Lukierski, J. and Stichel, P. C. and Zakrzewski, W. J.",
    title   = "{Galilean-invariant (2+1)-dimensional models with a Chern-Simons-like term and D=2 noncommutative geometry}",
    journal = "Ann. Phys.",
    volume  = "260",
    number  = "2",
    pages   = "224--249",
    year    = "1997",
    doi     = "10.1006/aphy.1997.5729"
}

@book{Dirac:1964,
    author    = "Dirac, P. A. M.",
    title     = "{Lectures on quantum mechanics}",
    publisher = "Belfer Graduate School of Science, Yeshiva University",
    address   = "New York",
    year      = "1964"
}

@book{Henneaux:1992,
    author    = "Henneaux, M. and Teitelboim, C.",
    title     = "{Quantization of gauge systems}",
    publisher = "Princeton University Press",
    address   = "Princeton, NJ",
    year      = "1992"
}
\end{multicols}

\end{document}